\documentclass[aps,prb,reprint,superscriptaddress,floatfix,amsmath,amssymb,nofootinbib]{revtex4-2}
\usepackage[T1]{fontenc}
\usepackage{lmodern}
\usepackage{graphicx}
\usepackage{amsmath}
\usepackage{float}
\usepackage{xurl}
\usepackage[colorlinks=true,linkcolor=blue,citecolor=blue,urlcolor=blue]{hyperref}
\hypersetup{pdftitle={A large language model mined database of defect levels in semiconductors},pdfauthor={Md Habibur Rahman, Yi Yang, Arun Mannodi-Kanakkithodi},pdfkeywords={point defects, charge transition levels, deep levels, semiconductors, database, literature mining, large language models}}
\graphicspath{{./}}

\AtBeginDocument{\setcitestyle{super}}
\makeatletter
\AtBeginDocument{%
}
\makeatother
\begin{document}

\title{A large language model mined database of defect levels in semiconductors}
\author{Md Habibur Rahman}
\email[Corresponding author: ]{imd.habiburrahman@gmail.com}
\author{Yi Yang}
\author{Arun Mannodi-Kanakkithodi}
\email[Corresponding author: ]{amannodi@purdue.edu}
\affiliation{School of Materials Engineering, Purdue University, West Lafayette, Indiana 47907, United States}

\begin{abstract}
Point defects can supply charge carriers or trap them in semiconductors. However, published defect levels are difficult to compare because studies use different calculation methods, band gaps, energy references, and defect labels. Here, we present \texttt{DefectLevelDB}, a database of 32,118 defect levels from 1,256 papers for 446 semiconductors, including 1,712 experimental levels. Each record links the reported energy to its reference band edge, band gap, calculation or measurement method, charge states, and the passage or table cell of the source from which it was read. We used Opus~5.0 to collect the levels from papers and published datasets, and four additional models, GPT Sol~6.1, Opus~5.5, Muse Spark~1.3, and Fable~5.2, to read every source again without seeing the stored values. A manual check of 130 levels named in 26 papers compared each record with its source. The records are released as data files and a searchable website for comparing calculated and measured levels, finding candidate defects for an experimental signal, and selecting dopants.
\end{abstract}

\maketitle

\section{Background \& Summary}

Point defects influence doping and carrier lifetimes in semiconductors. Shallow levels can supply free carriers at room temperature, as described by the hydrogen-like donor model of Kohn and Luttinger.\cite{kohn1955} Deep levels can capture electrons and holes and promote recombination through the processes described by Shockley, Read, and Hall.\cite{shockley1952,hall1952} Deep defects can also be useful in quantum technologies, such as the nitrogen--vacancy center in diamond, N$_{C}$+V$_{C}$.\cite{weber2010} \\

Several explanations connect defect chemistry with the locations of defect energy levels. Hjalmarson et al.\ showed that a large difference between the atomic orbital energies of an impurity and the replaced atom can move an impurity state away from the bands and into the gap.\cite{hjalmarson1980} Zakutayev et al.\ linked defect tolerance to an antibonding valence band maximum (VBM) in Cu$_{3}$N,\cite{zakutayev2014} and Brandt et al.\ derived related electronic-structure criteria from lead halide perovskites.\cite{brandt2015} Kurchin et al.\ showed that a cation with an ns$^{2}$ lone pair is not sufficient by itself to ensure shallow cation vacancies.\cite{kurchin2018} Lany and Zunger also showed that acceptor holes in oxides can become concentrated on individual oxygen atoms.\cite{lanyzunger2009} However, these explanations have generally been examined in distinct sets of materials. \\

Publications on defect calculations now cover many semiconductors, such as ZnO, GaN, MoS$_{2}$, and CsPbBr$_{3}$. Large datasets include zinc-blende semiconductors, halide perovskites, and the QPOD database of defects in two-dimensional and bulk materials.\cite{mannodi2022patterns,mannodi2022ees,qpod2022,sharma2025} However, the reported levels use different functionals, energy references, and defect labels, and are often available only in paper text or tables. Differences between semi-local and hybrid calculations within density functional theory (DFT) can also arise largely from changes in the band edge positions.\cite{alkauskas2008,broberg2023} A consistent comparison therefore requires the calculation method, band gap, and reference band edges to be recorded for every reported defect level. \\

Here, we present \texttt{DefectLevelDB}, a database of 32,118 defect levels from 1,256 papers (\textbf{Table~\ref{tab:sources}}), each linked to its original source. We used Opus~5.0 to collect the energy, defect label, charge states, and source passage of each defect level from the publications. GPT Sol~6.1, Opus~5.5, Muse Spark~1.3, and Fable~5.2 then read the same sources with the stored values hidden, and the validated levels constitute the database. These levels can be used to examine the likelihood of carrier recombination, the differences between defect calculations from semi-local generalized gradient approximation (GGA) and hybrid Heyd--Scuseria--Ernzerhof (HSE) functionals, doping with shallow donors and acceptors, and the agreement between DFT and experimental defect levels. To check the records against established defect chemistry and experiment, we also examined a subset of 2,154 isolated point defects in 164 semiconductors calculated with GGA functionals. \\

\begin{table*}[!tp]
\caption{Sources and composition of the \texttt{DefectLevelDB} database. The table summarizes the number of semiconductors and defect levels contributed by each source, including experimental levels. Each record is linked to its corresponding DOI and supporting passage or table cell. A dash indicates the absence of experimental levels, and each chemical composition is counted only once in the total. QPOD includes the biomag2D and biomag3D extensions (bulk hosts, impurities, and complexes). PBE: Perdew--Burke--Ernzerhof; LDA: local density approximation; MBA: modified band alignment.}
\label{tab:sources}
{\footnotesize
{\setlength{\tabcolsep}{4.5pt}
\begin{tabular}{@{}llrrr@{}}
\hline\hline
Source & Functional & Compounds & Levels & Experimental \\
\hline
Zinc-blende set\cite{mannodi2022patterns} & PBE & 34 & 7,128 & -- \\
QPOD\cite{qpod2022,sharma2025} & GGA-PBE & 20 & 11,726 & -- \\
Halide perovskites\cite{mannodi2022ees} & PBE & 93 & 222 & -- \\
Hybrid benchmark\cite{broberg2023} & Hybrid, each with PBE & 22 & 406 & -- \\
ZnSb$_2$O$_6$ and CsSnI$_3$\cite{jackson2022,khamdang2025} & PBE0, HSE06 & 2 & 90 & -- \\
Bulk h-BN database\cite{cholsuk2024,cholsuk2025} & HSE06 ($\alpha = 0.32$) & 1 & 286 & -- \\
III--V impurity workbook\cite{polak2021} & LDA, LDA+MBA, HSE & 9 & 4,794 & -- \\
LaFeO$_3$ defect table\cite{sun2022lafeo3} & PBEsol+$U$, scaled to HSE06 & 1 & 13 & -- \\
Selenium defect table\cite{kavanagh2025se} & HSE06 & 1 & 61 & -- \\
CeO$_2$ and SrMnO$_3$ vacancy levels\cite{lany2024} & HSE06 & 2 & 4 & -- \\
Other papers & as stated in each paper & 340 & 7,388 & 1,712 \\
\hline
Database in total & mixed & 446 & 32,118 & 1,712 \\
\hline\hline
\end{tabular}}}
\end{table*}

\section{Methods}

\subsection{Literature search and defect level collection}

We searched CrossRef by semiconductor family and journal for English-language papers published from 2010 onward. This search returned 11,363 results. We downloaded 5,544 full texts from open-access sources and publishers' text and data mining services, then converted the PDFs to text. Additional searches targeted experimental defect levels, semiconductors with few records, arXiv preprints from 2007 to 2026, and older journal articles. \\

\begin{figure*}[!t]
\centering
\includegraphics[width=0.94\textwidth]{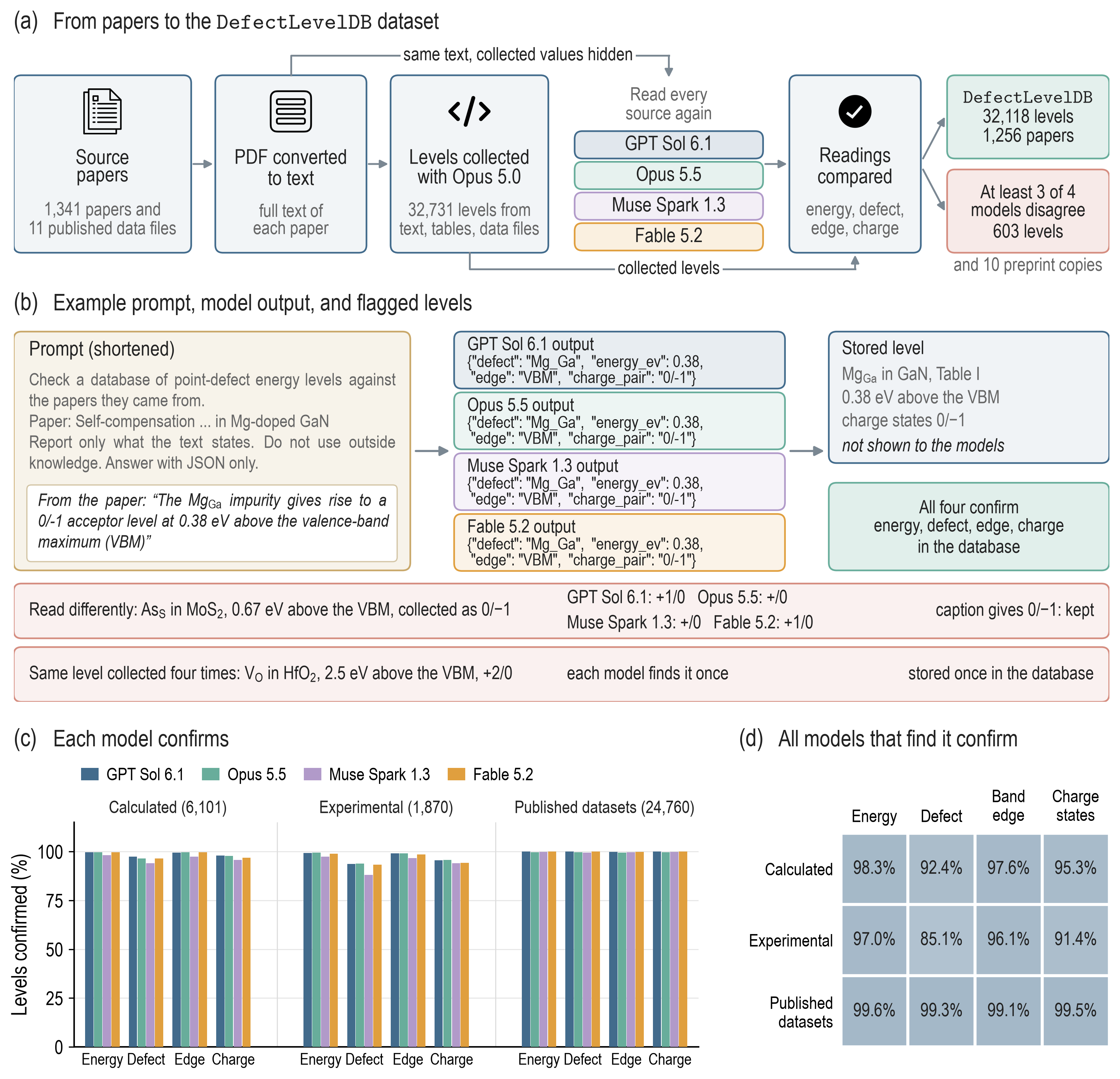}
\caption{Collection and validation of semiconductor defect levels using large language models (LLMs). (a) Workflow for literature collection, defect level extraction using Opus~5.0, and independent validation using GPT~Sol~6.1, Opus~5.5, Muse~Spark~1.3, and Fable~5.2 with the extracted values hidden. (b) Example validation prompt and model outputs for Mg$_{Ga}$ in GaN.\cite{src101103physrevb93165207} The As$_{S}$ level in MoS$_{2}$ was incorrectly assigned a $+1/0$ transition by all four validation models but retained as $0/-1$ after source verification,\cite{src101021acsnano4c08366} while the V$_{O}$ level in HfO$_{2}$, extracted four times, was retained once.\cite{src101021acsanm7b00124} (c) Percentage of levels confirmed by each model, grouped by record type and field. (d) Percentage of levels confirmed by all models that identified the corresponding field. Agreement percentages in (c) and (d) consider only fields reported in the source, with defect identities standardized to a common notation.}
\label{fig:three}
\end{figure*}

We used Opus~5.0 to collect defect levels from the text, tables, and associated data files (\textbf{Figure~\ref{fig:three}a}). Each record includes the semiconductor, defect, energy, reference band edge, calculation or measurement method, and supporting source passage. We also stored the charge states, crystal structure, and calculation details whenever these were reported. Eleven published datasets, described in thirteen papers, supplied 24,730 calculated levels (\textbf{Table~\ref{tab:sources}}), each referenced to the VBM of its own calculation. The database stores the band gap given by each source, and the analysis uses the gap of the same calculation, which for the zinc-blende set is the PBE gap listed next to the experimental gap. \\

\subsection{Automated checks against the source}

We used rule-based checks to determine whether the reported energy and supporting passage appeared in the source, whether the defect site belonged to the semiconductor, and whether the passage described a defect level rather than a band gap, formation energy, or a different compound. All 7,388 records with quoted passages contained text that appeared word for word in the source. \\

\subsection{Validation using GPT Sol~6.1, Opus~5.5, Muse Spark~1.3, and Fable~5.2}

We checked the extracted records using these different models which received the paper title, DOI, and source text extending 2,500 characters before and 1,000 characters after the cited passage. The stored defect values were hidden from the models. Each model returned the defect levels it identified in the supplied text. We matched a returned level to a stored level when their energies agreed within 0.01~eV; a stored level with no returned level within 0.01~eV counts as an energy disagreement for that model. We then compared the defect identity, charge states, reference band edge, reported quantity, and semiconductor. \\

Before comparing defect identities, we converted the stored and returned names into a common notation. Site-specific suffixes were grouped under the same defect identity for this comparison, so that V$_{Si}$-h was compared as V$_{Si}$. A level is eliminated from the database when at least three of the four models returned a different value for the same field. Of the 32,731 initially collected defect levels, 648 had at least one field for which at least three of the four models returned a value different from the stored value. Of these, 45 MoS$_{2}$ levels were kept after a check of the source, and the other 603 are outside the database. Ten further levels from preprints whose journal versions are also collected are counted once, under the journal version, so the database holds 32,118 levels. Section S1 of the Supplementary Information reports the agreement by record group and field. \\

\subsection{Analysis subset and locations in the band gap}

For dataset analysis, we selected thermodynamic charge transition levels referenced to the VBM or conduction band minimum (CBM). Each record required valid element labels and a band gap of at least 0.5~eV from the same calculation. Levels reported relative to the CBM were converted to a VBM reference using that band gap. The GGA subset includes calculations with PBE, PBEsol, or another GGA functional. Calculations using LDA, hybrid functionals, the SCAN meta-GGA, GW many-body perturbation theory, DFT+$U$ (a Hubbard correction), or band alignment corrections are excluded by design. The subset combines the three GGA studies in Table~\ref{tab:sources} and 400 levels from 62 other papers that use GGA functionals. \\

The resulting subset contains 8,272 grouped calculations. Each group is defined by a unique combination of source, functional, band gap, semiconductor, and defect. Of these groups, 2,154 describe isolated point defects in 164 semiconductors. We classified each defect using the in-gap level farthest from its nearest band edge. Defects were classified as shallow when this distance was below 0.2~eV, intermediate from 0.2 to below 0.5~eV, and deep at 0.5~eV or more. Defects without an in-gap level formed a separate group. For an illustrative emission prefactor $\nu \approx 10^{11}$~s$^{-1}$ and an emission time $\tau = \nu^{-1}\exp(\Delta E/k_{B}T)$ at 300~K, a level 0.5~eV from a band edge retains a carrier for about 2.5~ms, whereas a level 0.2~eV from the edge releases it within about 23~ns.\cite{lang1974} To assess negative-$U$ behavior, we examined the charge transition sequences of the 2,154 defects. Of these, 2,036 exhibited normally ordered adjacent charge transitions, and 109 exhibited stable transitions that bypassed an intermediate charge state. One defect exhibited an inverted pair of adjacent transitions, but replacing these with the thermodynamically stable transition did not change its classification as shallow, intermediate, or deep. The remaining eight defects could not be assessed. \\

\subsection{Band gap and random placement baselines}

We used logistic regression to estimate the probability that a defect is deep based only on its band gap:

\[
P(\mathrm{deep}) =
\frac{1}{1+\exp(-\beta_{0}-\beta_{1}E_{g})},
\]

where $E_{g}$ is the band gap. Fitting this model to the 2,154 isolated point defects gave $\beta_{0}=-2.48$ and $\beta_{1}=0.97$ eV$^{-1}$. For each defect class containing at least 20 defects, we calculated the average difference between the observed deep classification and the predicted probability. These differences are presented in \textbf{Figure~\ref{fig:gap}d}. A positive value means that a class contains more deep defects than predicted from its band gaps. Below 1~eV, where the deep class is impossible, this model still gives small probabilities (0.12 at 0.5~eV); the random placement baseline sets them to zero. \\

We estimated the 95\% intervals using 1,000 bootstrap resamples. Entire semiconductors, rather than individual defect records, were resampled together, and the logistic model was fitted again in each resample. We also used a random placement baseline to account for the number of levels associated with each defect. For a defect with $n$ in-gap levels, this baseline places those levels randomly within its own band gap. The probability that at least one level lies 0.5~eV or more from both band edges is given as follows:

\[
P_{random}(\mathrm{deep}) =
\begin{cases}
1-\left(\dfrac{1\,\mathrm{eV}}{E_{g}}\right)^{n},
& E_{g}>1\,\mathrm{eV},\\[6pt]
0,
& E_{g}\leq 1\,\mathrm{eV}.
\end{cases}
\] \\

\subsection{Chemical descriptors and sublattice pairs}

We identified the halogen as the anion in halides and the most electronegative element as the anion in other compounds. The valence offset of a substitution was defined as the valence of the added element minus that of the replaced atom. Electronegativity differences were calculated using Pauling values. The orbital descriptors were the outermost occupied s- and p-orbital eigenvalues of neutral atoms.\cite{kotochigova1997} We calculated each orbital difference as the impurity value minus the value for the replaced atom. Positive values therefore indicate that the impurity orbital lies higher in energy. To examine the effect of the impurity site, we selected pairs with the same impurity, binary semiconductor, crystal structure, source, calculation method, and band gap. Both sites were required to have an in-gap level. The resulting dataset contains 224 pairs, of which 221 come from QPOD.\cite{qpod2022} \\

\subsection{Functional comparison and comparison with experiment}

We compared PBE and hybrid functional results using the transitions between adjacent charge states reported by Broberg et al.\cite{broberg2023} Each level was measured from the VBM of its own calculation. Each experimental level was compared with the median of the levels calculated for the same semiconductor and defect in other papers (same polytype when both state one), each converted to the experimental band edge with its own band gap; the charge transition is left out because 484 of the 729 matched experimental levels state none. Section S3 of the Supplementary Information provides the full selection rules and robustness checks. \\

\subsection{Language editing}

Claude Opus~5.5 was used for grammar checking and readability of the manuscript text. \\

\section{Data Records}

The dataset is released as version data-v1.0 of the \texttt{DefectLevelDB} repository on GitHub.\cite{dataset} The release holds two tables, each provided as a comma-separated file (.csv) and as a gzip-compressed JSON Lines file (.jsonl.gz) with the same fields. The table \texttt{defectleveldb\_collected\_levels} has one row for each of the 32,731 collected levels, including the 613 levels outside the database. The table \texttt{defectleveldb\_model\_checks} has one row for each of the same levels, with the values read by GPT Sol~6.1, Opus~5.5, Muse Spark~1.3, and Fable~5.2 and the verdict of each model on each field. The two tables share the field \texttt{record\_id}, and \textbf{Table~\ref{tab:fields}} defines all fields. \\

A record belongs to the database when \texttt{in\_database} is true. For the other records, \texttt{removed\_on} names the field on which at least three of the four models disagreed with the stored value, and \texttt{copy\_of} gives the identifier of the journal record that replaces a preprint copy. The field \texttt{source\_check} gives the reason for keeping a flagged level after a check of the source. Records from published datasets carry the DOI and licence of the dataset, and records from papers carry the DOI of the paper and the quoted passage. Energies are in eV and are measured from the band edge, or the vacuum level, named in \texttt{reference\_edge}. \\

\begin{table*}[!t]
\caption{Description of the fields in the two data tables released with \texttt{DefectLevelDB}. The prefix \texttt{m} represents one of the four validation models: \texttt{sol61} (GPT Sol~6.1), \texttt{opus55} (Opus~5.5), \texttt{muse13} (Muse Spark~1.3), and \texttt{fable52} (Fable~5.2).}
\label{tab:fields}
{\footnotesize
{\setlength{\tabcolsep}{6pt}
\begin{tabular}{@{}lp{11.0cm}@{}}
\hline\hline
Field & Description \\
\hline
\multicolumn{2}{@{}l}{\textit{defectleveldb\_collected\_levels}}\\
\parbox[t]{6.0cm}{\raggedright \texttt{record\_id}} & Unique identifier of the level \\
\parbox[t]{6.0cm}{\raggedright \texttt{source}, \texttt{method}} & Paper or published dataset; calculation or experiment \\
\parbox[t]{6.0cm}{\raggedright \texttt{compound}, \texttt{formula}, \texttt{polymorph}} & Semiconductor as named in the source, its chemical formula, and its crystal structure when stated \\
\parbox[t]{6.0cm}{\raggedright \texttt{defect}, \texttt{defect\_type}, \texttt{site}} & Defect label, defect class (vacancy, interstitial, substitutional, antisite, complex, or dopant and impurity labels), and the site described in the source \\
\parbox[t]{6.0cm}{\raggedright \texttt{charge\_transition}} & Charge states of the level, such as 0/$-$1, or unspecified \\
\parbox[t]{6.0cm}{\raggedright \texttt{level\_ev}, \texttt{reference\_edge}} & Energy of the level (eV) and the reference from which it is measured (VBM, CBM, or vacuum) \\
\parbox[t]{6.0cm}{\raggedright \texttt{quantity}} & Type of reported quantity, such as thermal emission activation energy \\
\parbox[t]{6.0cm}{\raggedright \texttt{host\_gap\_ev}} & Band gap given by the source (eV) \\
\parbox[t]{6.0cm}{\raggedright \texttt{functional}, \texttt{technique}} & Exchange--correlation functional of a calculation; measurement technique of an experiment \\
\parbox[t]{6.0cm}{\raggedright \texttt{doi}, \texttt{title}, \texttt{journal}, \texttt{year}} & Bibliographic data of the source \\
\parbox[t]{6.0cm}{\raggedright \texttt{dataset\_doi}, \texttt{dataset\_license}} & DOI and licence of the published dataset that supplied the level \\
\parbox[t]{6.0cm}{\raggedright \texttt{evidence\_quote}} & Passage or table cell quoted from the source \\
\parbox[t]{6.0cm}{\raggedright \texttt{in\_database}} & True for the 32,118 levels in the database \\
\parbox[t]{6.0cm}{\raggedright \texttt{removed\_on}} & Field on which at least three of the four models disagreed (energy, defect, or charge) \\
\parbox[t]{6.0cm}{\raggedright \texttt{copy\_of}} & Record identifier of the journal version of a preprint record \\
\parbox[t]{6.0cm}{\raggedright \texttt{source\_check}} & Reason for retaining a flagged level after verification against the source \\
\hline
\multicolumn{2}{@{}l}{\textit{defectleveldb\_model\_checks}}\\
\parbox[t]{6.0cm}{\raggedright \texttt{record\_id}, \texttt{source}, \texttt{method}, \texttt{doi}, \texttt{compound}, \texttt{defect}} & As in the first table \\
\parbox[t]{6.0cm}{\raggedright \texttt{level\_ev}, \texttt{edge}, \texttt{charge}} & Stored energy, band edge, and charge states used in the comparison \\
\parbox[t]{6.0cm}{\raggedright \texttt{m\_energy\_ev}, \texttt{m\_defect}, \texttt{m\_charge\_pair}} & Energy, defect, and charge states returned by model \texttt{m} \\
\parbox[t]{6.0cm}{\raggedright \texttt{m\_energy}, \texttt{m\_defect\_verdict}, \texttt{m\_charge\_verdict}} & Verdict of model \texttt{m} on each field: agrees, differs, not stated, or no level found \\
\parbox[t]{6.0cm}{\raggedright \texttt{n\_energy\_not\_found}, \texttt{n\_defect\_differs}, \texttt{n\_charge\_differs}} & Number of models that disagree on each field \\
\parbox[t]{6.0cm}{\raggedright \texttt{in\_database}, \texttt{removed\_on}, \texttt{copy\_of}, \texttt{source\_check}} & As in the first table \\
\hline\hline
\end{tabular}}}
\end{table*}

\section{Data Overview}

\begin{figure*}[!tp]
\centering
\includegraphics[width=\textwidth]{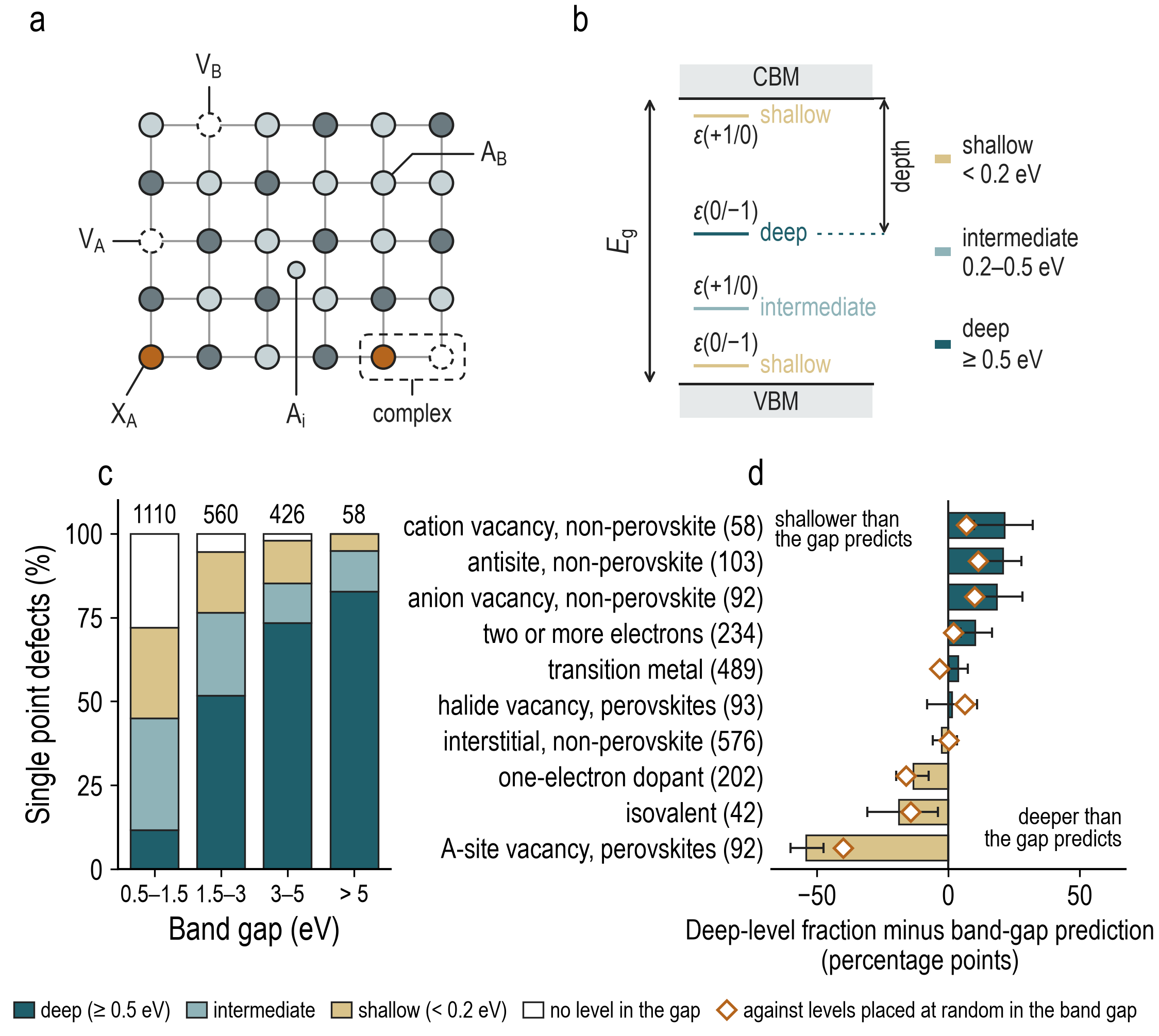}
\caption{Classification and statistical analysis of defect levels in semiconductors calculated using GGA functionals. (a) Schematic illustration of point defects in a binary semiconductor AB. (b) Classification of defect levels as shallow (below 0.2~eV), intermediate (0.2 to below 0.5~eV), or deep ($\geq$0.5~eV), based on their distance from the nearest band edge. (c) Distribution of shallow, intermediate, and deep defects, together with defects without in-gap levels, for 2,154 isolated point defects in 164 semiconductors across different band gap ranges. (d) Difference between the observed and band-gap-predicted deep-defect fractions for each defect class, expressed in percentage points with 95\% confidence intervals. Open diamonds indicate deviations from the random level placement baseline.}
\label{fig:gap}
\end{figure*}

\textbf{Figure~\ref{fig:gap}a} shows the point defects considered in a binary compound AB. We classify a defect level by its distance from the nearest band edge. Shallow levels are less than 0.2~eV away, intermediate levels are between 0.2 eV and 0.5~eV away, and deep levels are at least 0.5~eV away from a band edge (\textbf{Figure~\ref{fig:gap}b}). Across 2,154 point defects in 164 semiconductors, the fraction of defects with deep levels increases with the band gap (\textbf{Figure~\ref{fig:gap}c}), since a wider gap provides a longer energy range for a charge transition far from either band edge. \textbf{Figure~\ref{fig:gap}d} compares each defect class with a statistical model that predicts the deep-level fraction using only the band gap. \\

\section{Technical Validation}

We validated the records in three ways: four models read every source again, we checked a sample of levels by hand, and we compared the GGA subset with established defect chemistry and with experiment. \\

\subsection{Checks against the source by four models}

For magnesium replacing gallium in GaN, Mg$_{Ga}$, all four models returned the stored $0/-1$ level of 0.38~eV above the VBM (\textbf{Figure~\ref{fig:three}b}).\cite{src101103physrevb93165207} The four models confirmed the stored energy for almost every defect level (\textbf{Figure~\ref{fig:three}c,d}). Before comparing defect identities, we converted different names into a common notation, writing a divacancy in Ge as V$_{Ge}$+V$_{Ge}$ and the nitrogen--vacancy center in diamond as N$_{C}$+V$_{C}$.\cite{src10106311287764,src101016jcarbon201611031} The models confirmed the stored defect for 92.4\% of calculated levels and 85.1\% of experimental levels. Experimental comparisons were more difficult when papers used only a trap label, such as AgH1 for a center containing Ag and H in Si.\cite{src10106350297836} \\

These checks identified repeated extraction of the same level: one oxygen vacancy level in HfO$_{2}$, V$_{O}$, had been collected four times.\cite{src101021acsanm7b00124} A flagged level was kept when the source supports the stored value. For example, arsenic replacing sulfur in MoS$_{2}$, As$_{S}$, is stored with a $0/-1$ transition, and the four models returned $+1/0$ from a table header copied from another table, whereas the caption and the text define this level from the charge states $0$ and $-1$.\cite{src101021acsnano4c08366} The 45 levels of that table were kept. \\

\begin{table*}[!t]
\caption{Manual validation of defect levels against their original publications. A total of 130 defect levels from 26 publications were examined to assess their presence in the database and the accuracy of the extracted energies, defect identities, and charge states. Examples of discrepancies are provided.}
\label{tab:manual}
{\footnotesize
{\setlength{\tabcolsep}{7pt}
\begin{tabular}{@{}lrrp{7.4cm}@{}}
\hline\hline
Field & Checked & Agree & Disagreements (example) \\
\hline
Named level present & 130 & 128 (98\%) & 2 absent (C$_{B}$ and C$_{N}$ in monolayer BN) \\
Energy & 128 & 128 (100\%) & None; last-digit rounding only (V$_{B}$ in monolayer BN) \\
Defect label & 128 & 127 (99\%) & 1 stored under a group-III donor label (V$_{Cd}$+Al in CdTe) \\
Charge states & 128 & 127 (99\%) & 1 left unstated (Mg$_{Ga}$ in an AlN/GaN superlattice) \\
\hline\hline
\end{tabular}}}
\end{table*}

\subsection{Manual check}

We also manually checked 130 levels named in 26 papers against the original text, tables, and figures (\textbf{Table~\ref{tab:manual}}). Of these, 128 were present in the database, and all 128 stored energies agreed with the sources, allowing for minor rounding differences. We found that defect identities and charge states each matched the associated publication for 127 of the 128 levels. A second round of 47 levels from 8 papers, 44 of them calculated, agreed with the sources in every field. The one defect that differed is in CdTe: the paper names a cadmium vacancy bound to aluminum, V$_{Cd}$+Al, and the database stores a cadmium vacancy bound to a group-III donor.\cite{furgolle1974} This audit supports the source consistency of the checked records. \\

\begin{table*}[!t]
\centering
\caption{Defects that consistently introduce deep levels or do not introduce deep levels across different semiconductors. The analysis includes defects reported in at least three compounds with GGA band gaps of at least 1.5~eV. Consistently deep defects are those classified as deep in at least 80\% of the calculations. The typical distance represents the median distance of the deepest in-gap level from the nearest band edge. The reference band edge is specified when this level lies in the same half of the band gap in at least 70\% of the calculations. Deep/total indicates the number of calculations yielding deep defects relative to the total. RE$_3$GaO$_6$ denotes rare-earth gallates (RE = La, Nd, Gd, Tb, Dy, Ho, Er, and Lu), and the Bi--Se oxides include Bi$_2$SeO$_5$, Bi$_2$Se$_3$O$_9$, and Bi$_2$Se$_3$O$_{10}$. MA: methylammonium; FA: formamidinium.}
\label{tab:catalogue}
\scriptsize\renewcommand{\arraystretch}{0.9}
\begin{tabular}{@{}p{3.0cm}p{5.4cm}p{2.1cm}cp{4.2cm}@{}}
\hline\hline
Defect & Semiconductors & Typical distance from edge (eV) & Deep/total & Chemical origin \\
\hline
\multicolumn{5}{@{}l}{\textit{Deep}}\\
V$_{C}$ & C, GeC, SiC & 1.4 & 4/4 & Broken short, strong covalent bonds \\
V$_{O}$ & HfO$_2$, eight RE$_3$GaO$_6$, three Bi--Se oxides, Ga$_2$O$_3$, SiO$_2$, ScBO$_3$, SrSnO$_3$, Y$_3$Al$_5$O$_{12}$, ZnO, ZrO$_2$ & 1.2 & 41/42 & Cation dangling bonds in an oxide \\
V$_{Ga}$ & Ga$_2$O$_3$, GaN, GaP & 0.7 & 5/6 & Anion dangling bonds \\
V$_{Cl}$ (perovskite) & 24 chloride perovskites & 0.85, below CBM & 24/27 & Empty halide site in an ionic lattice \\
Al$_{N}$, B$_{N}$, Ga$_{N}$, Ge$_{N}$, Si$_{N}$ & AlN, BN, GaN & 1.4--1.9 & 24/26 & Cation on the anion site: large electronegativity mismatch \\
Sc$_{N}$, Ti$_{N}$, Cr$_{N}$, Fe$_{N}$, Co$_{N}$ & AlN, BN, GaN & 1.2--1.9 & 19/20 & Localized d states on the anion site \\
Ga$_{O}$ & CaO, Ga$_2$O$_3$, SiO$_2$ & 1.1, below CBM & 5/5 & Cation on the anion site of an oxide \\
Al$_{S}$, C$_{S}$, V$_{S}$ (vanadium) & CaS, GeS, MoS$_2$, SnS$_2$, WS$_2$ & 0.65--0.8 & 13/15 & Atom with fewer valence electrons on the anion site \\
O$_{i}$ & BaSnO$_3$, CaSnO$_3$, Ga$_2$O$_3$, GeC, HfO$_2$, SrSnO$_3$ & 1.0, above VBM & 8/8 & Excess oxygen with unfilled p states \\
Ca$_{i}$, Sc$_{i}$, Ti$_{i}$ & AlN, C, CaF$_2$; BN, ScBO$_3$, ZnS; GaP, LiAlH$_4$, ZnS & 0.7--1.7 & 9/9 & Electropositive metal atom in an interstitial void \\
Al$_{i}$, B$_{i}$, N$_{i}$ & AlN, AlP, GeC, ZnS; AlP, BN, ScBO$_3$; AlN, BN, GaN, GeC & 0.7--1.8 & 18/22 & Interstitial atom in a covalent lattice \\
\multicolumn{5}{@{}l}{\textit{Never deep}}\\
Li$_{i}$ & AlN, GaP, ZnS & 0.03, below CBM & 0/3 & Alkali s electron given to the conduction band \\
Cl$_{S}$, Br$_{S}$ & CaS, GeS, MoS$_2$, WS$_2$ & 0.2, below CBM & 0/12 & One-electron donor on the anion site \\
B$_{S}$ & CaS, GeS, MoS$_2$, SnS$_2$, WS$_2$ & 0.16, above VBM & 0/5 & Three-electron acceptor on the anion site \\
N$_{S}$ & CaS, GeS, MoS$_2$, SnS$_2$, WS$_2$, ZnS & 0.26, above VBM & 0/6 & One-electron acceptor on the anion site \\
B$_{C}$ & C, GeC, SiC & 0.31, above VBM & 0/3 & One-electron acceptor in a covalent lattice \\
V$_{Cs}$, V$_{K}$, V$_{Rb}$, V$_{MA}$, V$_{FA}$ (perovskite) & 11--16 halide perovskites each & none to 0.3, above VBM & 0/67 & Ionic A cation absent from the band edges \\
\hline\hline
\end{tabular}
\end{table*}

\subsection{Defects that are consistently deep or never deep}

Some defects show similar behavior across different semiconductors. \textbf{Table~\ref{tab:catalogue}} lists defects that are deep in at least 80\% of the reported calculations, or never deep in any of the calculations examined. This comparison includes materials with calculated band gaps of at least 1.5~eV and defects reported in at least three compounds. \\

Anion vacancies often produce deep levels, such as carbon vacancies in SiC, V$_{C}$, and oxygen vacancies in HfO$_{2}$, V$_{O}$. Removing the atoms breaks bonds and leaves electronic states that can lie far from the band edges. Experimental measurements support some of these assignments. The Z$_{1/2}$ center in SiC, which is related to the carbon vacancy, has an observed level about 0.5--0.7~eV below the CBM, while the EL2 center associated with arsenic replacing gallium in GaAs, As$_{Ga}$,\cite{dabrowski1988} has a level about 0.75--0.83~eV below the CBM.\cite{son2012,aziz2013,bencherifa1987} In HfO$_{2}$, a band of occupied states near the middle of the gap has been attributed to charged oxygen vacancies.\cite{li2006hfo2} \\

Deep levels are also common when cations replace nitrogen in the III-N compounds AlN, BN, and GaN, as for aluminum replacing nitrogen, Al$_{N}$, and silicon replacing nitrogen, Si$_{N}$. The large difference in how these atoms and nitrogen attract electrons can help produce deeper levels. Hybrid functional calculations report similar behavior for gallium replacing nitrogen in GaN, Ga$_{N}$, and boron replacing nitrogen in hexagonal BN, B$_{N}$.\cite{lyons2017,weston2018} Oxygen interstitials, O$_{i}$, are also deep in every compound where they are reported in this subset. In HfO$_{2}$, a second band of occupied states about 0.5~eV above the VBM has been attributed to oxygen interstitial defects.\cite{li2006hfo2} \\

Other defects remain close to a band edge or introduce no level inside the gap. These include substitutions that add or remove one electron, such as chlorine replacing sulfur, Cl$_{S}$, and boron replacing carbon, B$_{C}$, as well as lithium interstitials, Li$_{i}$, and A-site vacancies in halide perovskites, such as cesium vacancies in CsPbBr$_{3}$, V$_{Cs}$. Many of these defects change the surrounding bonds only slightly. Experiment supports the boron case in diamond, where Hall measurements give an acceptor level about 0.36~eV above the VBM.\cite{seki2024} Earlier calculations for CH$_{3}$NH$_{3}$PbI$_{3}$ found that the dominant intrinsic defects create only shallow levels.\cite{yin2014} Later calculations for the same compound identified interstitial iodine as an electron and hole trap.\cite{meggiolaro2018} In the database, ``never deep'' does not necessarily mean ``always shallow'': some levels are intermediate, while some defects have no levels in the gap. \\

\subsection{Effect of the band gap}

Experimental dopant levels show the same behavior with increasing band gap as \textbf{Figure~\ref{fig:gap}c}: the magnesium acceptor lies about 0.2~eV above the VBM in GaN and about 0.5~eV in AlN, while the silicon donor also becomes deeper from AlGaN to AlN.\cite{nguyen2001,nam2003,collazo2011} Individual dopants can depart from this trend. In the wide-gap oxide $\beta$-Ga$_{2}$O$_{3}$, silicon and germanium donors remain shallow, about 0.03~eV below the CBM, while the magnesium acceptor is deep.\cite{neal2018} \\

\begin{figure*}[!tp]
\centering
\includegraphics[width=0.92\textwidth]{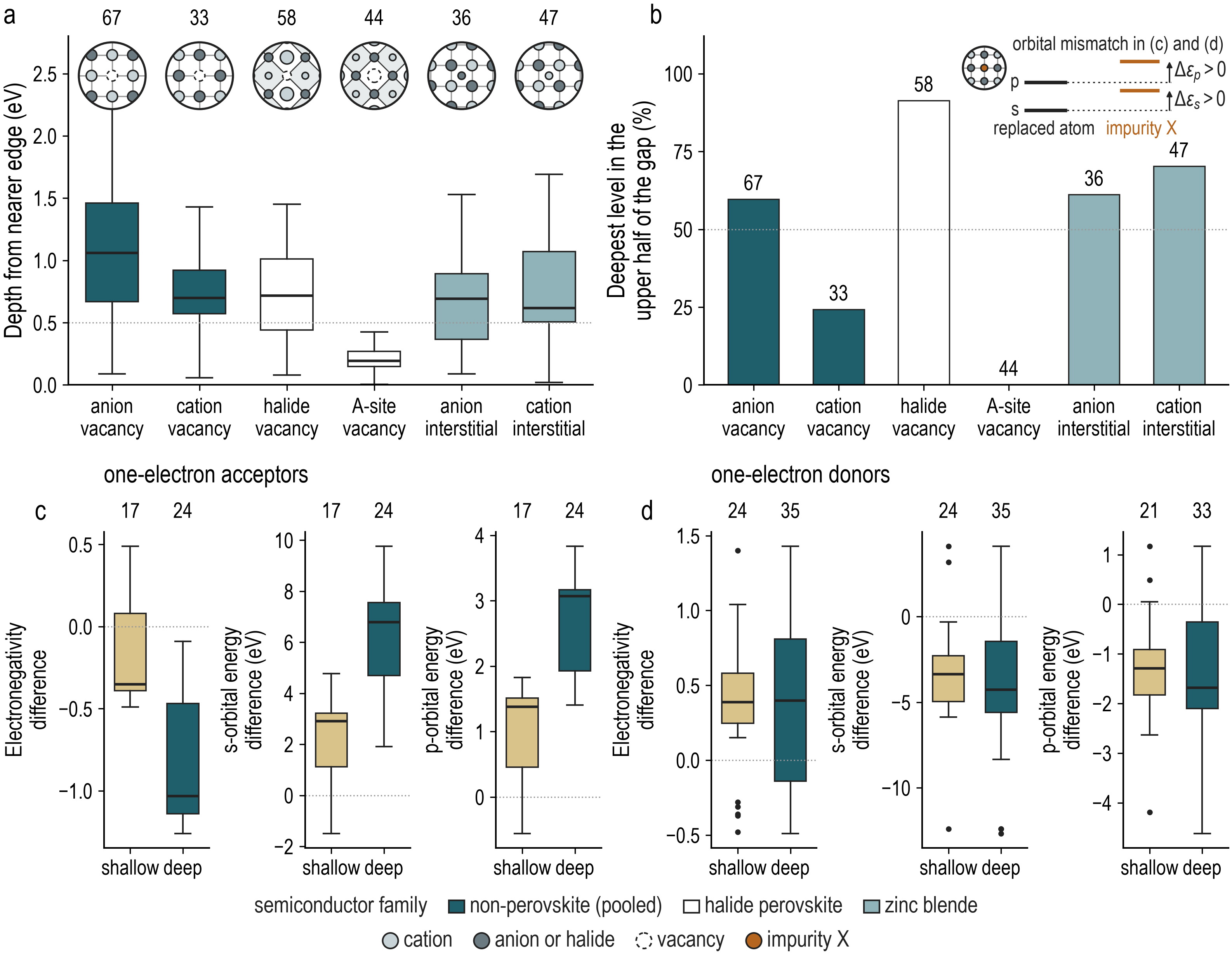}
\caption{Effect of defect chemistry and orbital energy mismatch on defect levels. The analysis includes GGA calculations with band gaps of at least 1.5~eV. (a) Distance of the deepest in-gap level from the nearest band edge for different vacancy and interstitial classes. (b) Fraction of these levels located in the upper half of the band gap. (c,d) Differences in electronegativity and atomic $s$- and $p$-orbital energies between the impurity and the replaced atom for shallow and deep one-electron acceptors (c) and donors (d). Numbers indicate the number of defects in each group.}
\label{fig:orbital}
\end{figure*}

Outside of halide perovskites, vacancies and antisite substitutions produce deep levels more often than the band gap model predicts (\textbf{Figure~\ref{fig:gap}d}), as for silicon vacancies in SiC, V$_{Si}$, and aluminum replacing nitrogen in AlN, Al$_{N}$. These defects often produce several transition levels because they break or rearrange multiple bonds. Experiments resolve such sets of levels. The Z$_{1/2}$ and EH$_{6/7}$ centers in 4H-SiC, with DLTS activation energies of about 0.6~eV and 1.8~eV below the CBM, respectively, are assigned to two charge transitions of the carbon vacancy.\cite{pastuovic2017} Having a large number of defect levels increases the chance that at least one is deep. When we compare these defects with the same number of levels placed randomly inside the gap, much of their excess deep-level fraction disappears. However, the $0/-1$ level of anion vacancies lies at least 0.5~eV above the VBM in all 27 non-perovskite calculations that place it in the gap, more often than the band gap model predicts (\textbf{Figure S4b}). \\

Substitutions that add or remove one electron produce fewer deep levels than either comparison predicts. Some examples include fluorine replacing oxygen in CaO, F$_{O}$, and aluminum replacing silicon in SiC, Al$_{Si}$. Experimental levels of such dopants also lie close to a band edge, such as the arsenic substitution on the tellurium site in CdTe, As$_{Te}$, which has an acceptor level less than 0.1~eV above the VBM.\cite{nagaoka2017,ablekim2017} The calculated level of copper replacing cadmium in CdTe, Cu$_{Cd}$, 0.16~eV above the VBM, matches the measured value of about 0.15~eV.\cite{kuciauskas2015} Donors in the same compound show a mismatch: the semi-local functional calculated levels of indium replacing cadmium, In$_{Cd}$, and chlorine replacing tellurium, Cl$_{Te}$, lie 1.09 and 1.18~eV above the VBM, 0.3--0.4~eV below the CBM for the measured band gap of about 1.5~eV, whereas the measured donor ionization energies are about 0.014~eV.\cite{francou1990} \\

Substitutions between atoms with the same valence often introduce no level inside the gap, as for selenium replacing tellurium in CdTe, Se$_{Te}$. Experiments show exceptions when the impurity differs strongly from the replaced atom. For example, nitrogen replacing phosphorus in GaP binds an electron and a hole, and oxygen replacing tellurium in ZnTe leads to its own luminescence.\cite{thomas1966,luo2005} A-site vacancies in halide perovskites show the clearest exception to the band gap trend. None are deep in the calculations examined, although their band gaps alone predict deep levels in about half of the cases. \\

\subsection{Vacancies, interstitials, and substitutional impurities}

When a vacancy forms in a crystal, neighboring atoms are left with dangling bonds which help explain where vacancy energy levels might appear in the band gap. For band gaps of at least 1.5~eV, the deepest level of most anion vacancies lies in the upper half of the gap, as for nitrogen vacancies in BN, V$_{N}$, and sulfur vacancies in ZnS, V$_{S}$. These vacancies leave dangling bonds on neighboring cations, whose electronic states are related to the conduction band. Most cation vacancies show the opposite pattern: their deepest level lies in the lower half of the gap because they leave dangling bonds on neighboring anions, as for aluminum vacancies in AlN, V$_{Al}$, and zinc vacancies in ZnS, V$_{Zn}$ (\textbf{Figure~\ref{fig:orbital}a,b}). Experimental assignments follow this pattern. For instance, levels assigned to the phosphorus vacancy in GaP, the nitrogen vacancy in GaN, and the sulfur vacancy in MoS$_{2}$ and WS$_{2}$, all lie near the CBM, while levels assigned to the gallium vacancy in GaP and the cadmium vacancy in CdTe lie in the lower half of the band gap closer to the VBM.\cite{kaminski2011,horita2021,ci2020,wichrowska2021} ZnO is an exception: photo-EPR measurements suggest that the ground state of the neutral oxygen vacancy lies about 1.3~eV above the VBM, in the lower half of the gap.\cite{evans2008} \\

The surrounding anions also make a difference. In the calculations examined in this work, cation vacancies are never deep in iodides, bromides, or chlorides, where nearly all of them are A-site vacancies in halide perovskites, but they are deep in 8 of 13 oxides (\textbf{Figure S1}), where holes created by removing a cation can become concentrated on individual O atoms.\cite{lanyzunger2009} Electron paramagnetic resonance shows this in $\beta$-Ga$_{2}$O$_{3}$, where the hole at a gallium vacancy sits on one neighboring oxygen atom.\cite{kananen2017} Semi-local DFT functionals capture this localization only partly: the $0/-1$ level of the zinc vacancy in ZnO, V$_{Zn}$, lies 0.34~eV above the VBM in the GGA zinc-blende dataset and 1.40~eV in a hybrid functional calculation for wurtzite ZnO in which the holes localize on individual neighboring oxygen atoms.\cite{frodason2017} \\

Halide perovskites follow the same vacancy pattern. Their deepest halogen vacancy level lies in the upper half of the gap in 53 of 58 cases, such as chlorine vacancies in CsPbCl$_{3}$ (V$_{Cl}$), 1.53~eV above the VBM in a 2.21~eV gap, and iodine vacancies in FAPbI$_{3}$ (V$_{I}$), 1.40~eV above the VBM in a 1.94~eV gap. Their A-site vacancies remain close to the VBM because the A cation contributes little to either band edge.\cite{brandt2015} Halogen vacancies are deep in most chloride perovskites and especially in Ca- and Sr-based compounds with wide band gaps, such as CsCaCl$_{3}$. Experiments on CsPbCl$_{3}$, CsPbBr$_{3}$, and CsPbI$_{3}$ nanocrystals also report that carrier trapping at halogen vacancies differs among the three halides.\cite{nenon2018} Experimental trap signals in halide perovskites are difficult to assign to specific point defects, since mobile ions also contribute to the response.\cite{futscher2022} \\

The deepest interstitial defect levels typically lie 0.6--0.7~eV from the nearest band edge and usually fall in the upper half of the gap. Their behavior nevertheless depends strongly on the added atom and the symmetry of the interstitial site. Metal interstitials and extra host atoms often produce deep levels, as for calcium interstitials in AlN, Ca$_{i}$, and nitrogen interstitials in GaN, N$_{i}$. In GaN, an electron trap 0.98~eV below the CBM has been assigned to the nitrogen interstitial.\cite{horita2021} Lithium interstitials behave differently: they donate their outer electron to the conduction band and remain shallow in AlN, GaP, and ZnS. Shallow lithium donors are also known from experiments on silicon and rutile TiO$_{2}$.\cite{gilmer1965,acket1966} \\

\begin{figure*}[!tp]
\centering
\includegraphics[width=0.86\textwidth]{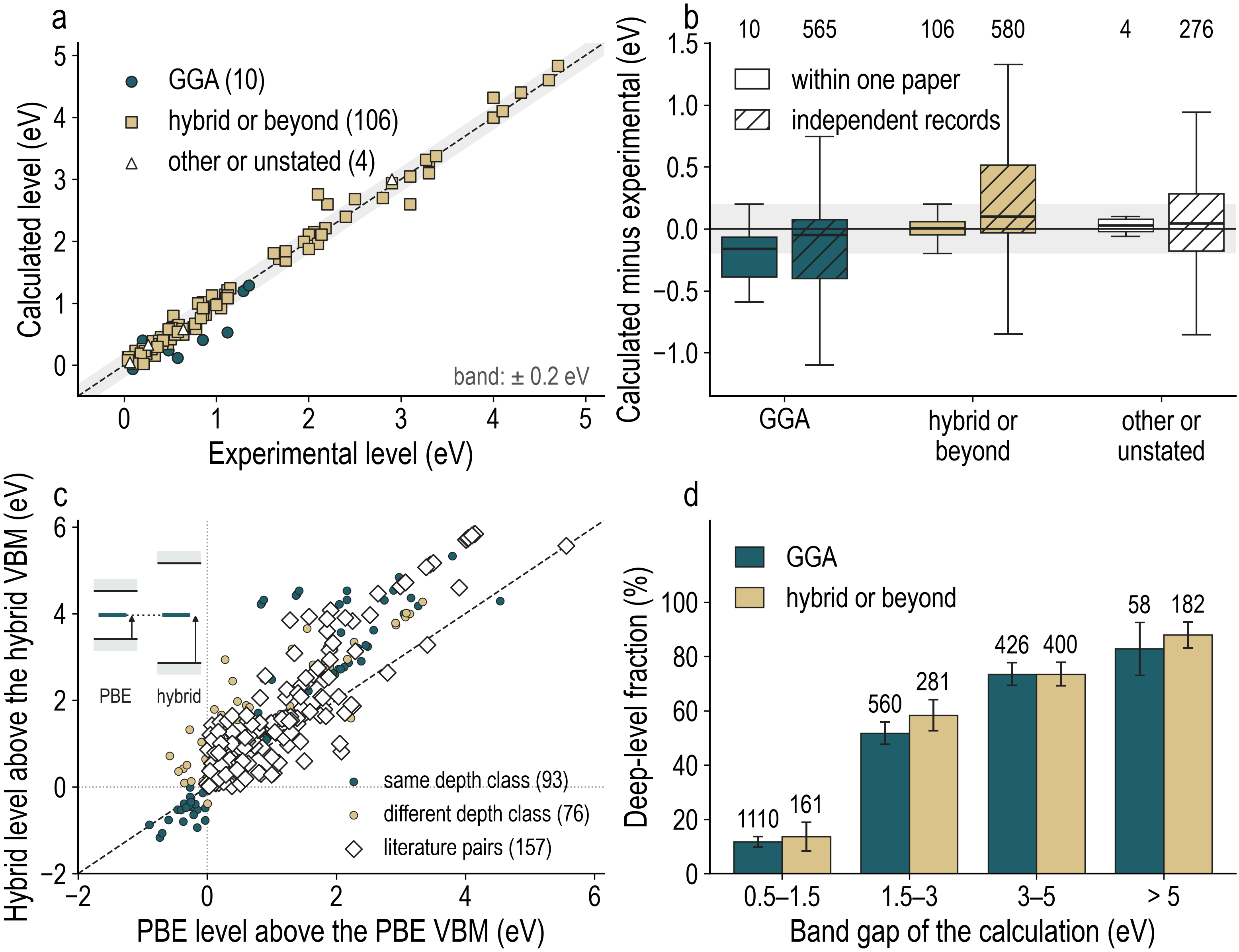}
\caption{Comparison of calculated and experimental defect levels and the effect of exchange--correlation functionals. (a) Comparison of calculated and experimental levels for 120 defects reported in the same paper. The gray region indicates agreement within $\pm0.2$~eV. (b) Differences between calculated and experimental levels, grouped by functional class, for records from the same paper (unhatched) and 729 experimental levels matched to calculations from other papers (hatched). (c) Comparison of PBE and hybrid functional levels for 169 charge transitions in 22 semiconductors,\cite{broberg2023} referenced to their respective valence band maxima. Colors indicate agreement in defect level classification, and diamonds represent 157 additional levels from the literature. (d) Fraction of deep defects across different band gap ranges for GGA and higher-level methods (hybrid functionals, GW, and Koopmans-tuned methods), with 95\% confidence intervals.}
\label{fig:functional}
\end{figure*}

For substitutional impurities, the difference in valence electron count helps explain the deep-level fraction. Substitutions that add or remove two or more electrons produce deeper levels more often than those that add or remove one (\textbf{Figure S2}). Silicon gives an experimental example: sulfur, selenium, and zinc, which differ from silicon by two electrons in the valence shell, each have a level 0.46--0.62~eV from a band edge.\cite{ban2023} \\

Within the one-electron acceptor group, deep levels are associated with impurity atomic orbitals that lie much higher in energy than those of the replaced atom. The median differences in the s- and p-orbital energies are more than twice as large for deep acceptors as for shallow acceptors (\textbf{Figure~\ref{fig:orbital}c}). A larger mismatch can move an impurity level away from a band edge and into the gap.\cite{hjalmarson1980} This helps explain site-dependent behavior. For example, aluminum replacing carbon in SiC, Al$_{C}$, is deep, whereas aluminum replacing silicon, Al$_{Si}$, is shallow. The calculated Al$_{Si}$ level, 0.18~eV above the VBM, is close to an experimental level in 4H-SiC that has been tentatively assigned to aluminum.\cite{bathen2024} \\

Two well-studied deep acceptors follow the same pattern, with the impurity p orbital above that of the replaced atom. Nitrogen replacing oxygen in ZnO, N$_{O}$, is a deep acceptor in experiment, and hybrid functional calculations and experiment both place carbon replacing nitrogen in GaN, C$_{N}$, about 0.9~eV above the VBM.\cite{tarun2011,lyons2010,narita2018} The semi-local values are smaller for both acceptors and differ from experiment (0.32~eV for C$_{N}$ in GaN and 0.3--0.5~eV for N$_{O}$ in ZnO).\cite{qpod2022,sakong2013} Zinc replacing gallium in GaN, Zn$_{Ga}$, shows agreement: the semi-local level, 0.32~eV above the VBM, is close to the acceptor energy obtained from its blue luminescence band.\cite{demchenko2013,reshchikov2016} For donors, these descriptors do not clearly separate shallow and deep levels (\textbf{Figure~\ref{fig:orbital}d}), and the band gap remains an important factor. \\

\subsection{Changing the impurity site for a fixed band gap}

The same impurity can produce very different levels depending on which atom it replaces. To examine this effect, we compared defect pairs with the same semiconductor, crystal structure, source, calculation method, and band gap. Only the impurity site changes, and the differences can be large (\textbf{Figure S3a}). Germanium in AlN produces a level 0.14~eV from the nearest band edge on the aluminum site, but 1.90~eV away on the nitrogen site (Ge$_{Al}$ and Ge$_{N}$, respectively). Experiment supports the shallow level on the aluminum site: germanium-doped AlN shows a donor ionization energy of about 0.08~eV.\cite{bagheri2023} Aluminum in CaO behaves similarly: it is shallow on the calcium site, Al$_{Ca}$, but deep on the oxygen site, Al$_{O}$. \\

Carbon in monolayer BN shows the opposite behavior: its level is deep on the boron site, C$_{B}$, but shallow on the nitrogen site, C$_{N}$. Hybrid functional calculations for bulk hexagonal BN place the carbon level deep on both sites.\cite{weston2018} Boron in 4H-SiC is an experimental example of site dependence: a level 0.2--0.3~eV above the VBM is assigned to boron on the silicon site, and the D center near 0.6~eV to boron on the carbon site.\cite{knezevic2023,bathen2024} The semi-local calculations give the same order with a smaller separation (0.18 eV and 0.31~eV). About half of the compared defect pairs change their depth category when the impurity moves between sites. A smaller fraction switches completely between shallow and deep (\textbf{Figure S3b}). \\

\subsection{Experiment versus DFT and the effect of the functional}

We compared defect levels calculated using DFT with experimental measurements (\textbf{Figure~\ref{fig:functional}a,b}). When the calculation and measurement are reported in the same paper, 111 of the 120 defects agree within 0.2~eV, although such papers often use the calculation to assign the measured level. Earlier benchmarks of hybrid functionals against well-characterized defects also reported accurate levels,\cite{deak2010} such as errors within 0.2~eV for the arsenic antisite in GaAs.\cite{komsa2011} The agreement is weaker when experimental measurements are matched with calculations from other papers. About half agree within 0.2~eV, while most agree within 0.5~eV. Some differences are substantial: iron replacing gallium in GaN, Fe$_{Ga}$, is measured 0.6--0.7~eV below the CBM in two experimental studies, but calculations in four other papers place it more than twice as far below that edge.\cite{src10106314793196,malguth2006} \\

Published calculations can therefore guide the identification of deep levels, but differences of a few tenths of an eV matter when deciding whether a level is shallow. The choice of functional can also substantially change the calculated levels, as expected. In the benchmark shown in \textbf{Figure~\ref{fig:functional}c}, PBE levels lie a median of 0.54~eV below the corresponding hybrid functional levels when each is measured from its own VBM.\cite{broberg2023} Correcting for the calculated shifts of the band edges reduces the median difference to 0.10~eV. This suggests that much of the difference between PBE and hybrid results comes from changes in the band edge positions, consistent with earlier work, including calculations for native defects in GaN and the arsenic antisite in GaAs.\cite{alkauskas2008,lyons2017,komsa2011} \\

Defect levels from hybrid functionals and from many-body perturbation theory also correspond once the band edge positions are treated consistently.\cite{chen2013} The arsenic antisite defect As$_{Ga}$ in GaAs shows the size of the shift: its $+1/0$ level lies 0.29~eV above the VBM from PBE and 0.80~eV from a hybrid functional, and the latter value is closer to the EL2 level measured from experiment.\cite{mannodi2022patterns,polak2021} Despite these differences for individual defects, calculations with GGA and with hybrid functionals lead to similar fractions of deep defects within the same band gap ranges (\textbf{Figure~\ref{fig:functional}d}). These fractions come from different sets of defects: for the same 93 benchmark transitions that lie in the gap in both calculations, 27 are deep with PBE and 58 with the hybrid functional. \\

Experiment supports several of the trends in the GGA subset and differs for some. The agreement includes the deep levels of anion vacancies and antisites, such as V$_{C}$ in SiC and As$_{Ga}$ in GaAs; the shallow acceptor levels of one-electron substitutions, such as Cu$_{Cd}$ and As$_{Te}$ in CdTe; the opposite gap positions of the anion and cation vacancies in GaP, V$_{P}$ and V$_{Ga}$; and the site dependence of boron in 4H-SiC. The semi-local values differ from experiment for shallow donors, which lie too far below the CBM, as for In$_{Cd}$ and Cl$_{Te}$ in CdTe, and for acceptors on anion sites in oxides and nitrides, which lie too close to the VBM, as for N$_{O}$ in ZnO and C$_{N}$ in GaN. The oxygen vacancy in ZnO is a further exception to the vacancy trend, with its level in the lower half of the band gap. \\

\section{Usage Notes}

\begin{figure*}[!tp]
\centering
\includegraphics[width=\textwidth]{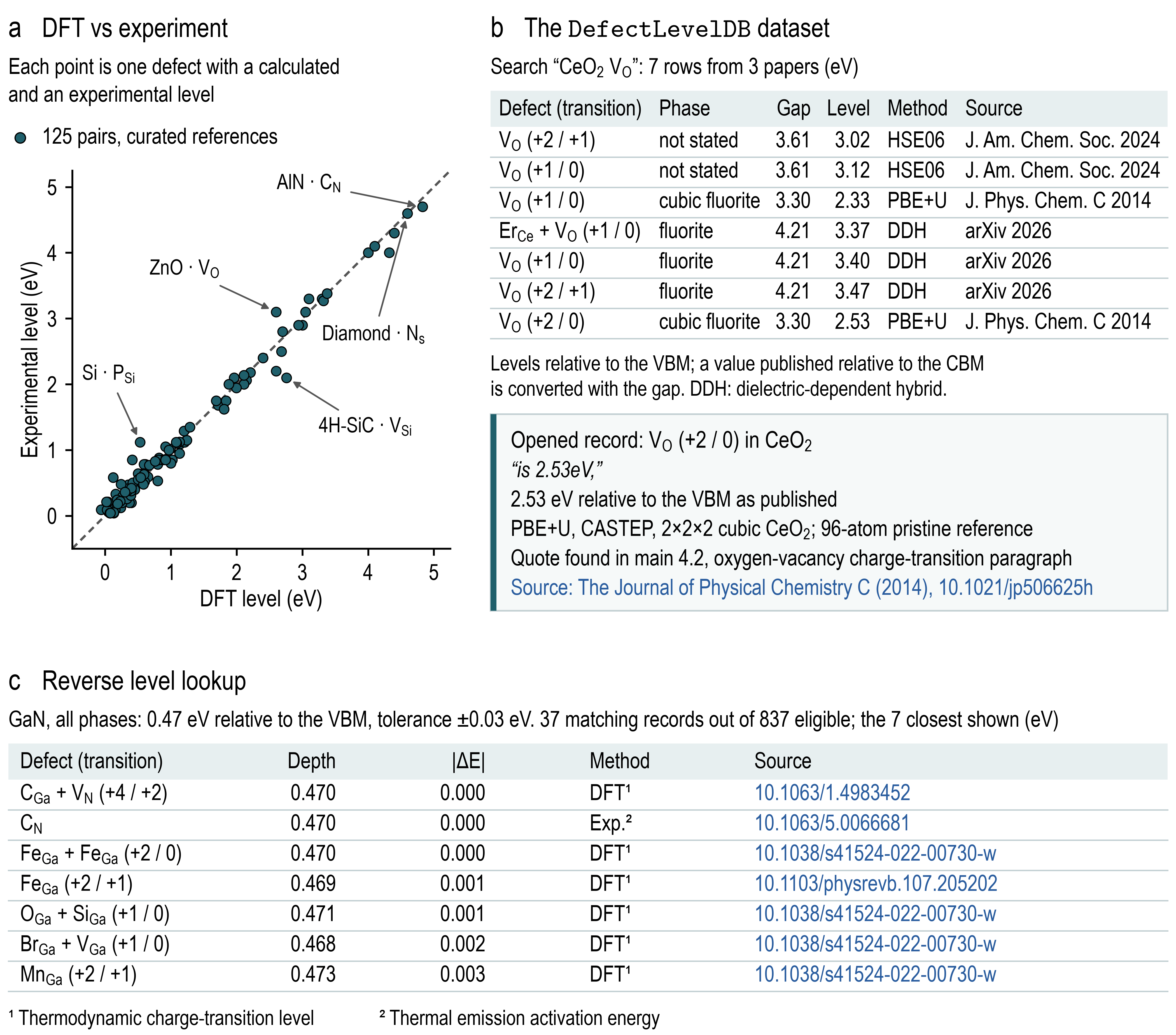}
\caption{Overview of the \texttt{DefectLevelDB} website and its search capabilities. (a) Comparison of DFT and experimental defect levels for 125 defects reported in the same paper, including five LDA pairs excluded from Figure~\ref{fig:functional}a. (b) Search results for V$_{O}$ in CeO$_{2}$, showing seven defect levels from three publications, including an Er$_{Ce}$+V$_{O}$ complex.\cite{lany2024,huang2014ceo2,somjit2026ceo2} DDH denotes the dielectric-dependent hybrid functional. (c) Reverse lookup of candidate defects in GaN with energy levels within $\pm0.03$~eV of 0.47~eV above the VBM.\cite{src10106314983452,c106350066681,qpod2022,schultz2023gan}}
\label{fig:web}
\end{figure*}

The \texttt{DefectLevelDB} website (\url{https://defectleveldb.defect-informatics.org/defectleveldb/}) provides access to all the collected DFT and experimental defect levels together with their sources and relevant calculation details. \textbf{Figure~\ref{fig:web}} shows three main tabs from the website. The DFT-versus-experiment tab compares calculated and experimental levels reported in the same paper (\textbf{Figure~\ref{fig:web}a}). Most points lie close to the line of parity, while labels identify cases with notable differences, such as oxygen vacancies in ZnO, V$_{O}$, and silicon vacancies in 4H-SiC, V$_{Si}$. \\

The dataset tab allows users to search by semiconductor and defect (\textbf{Figure~\ref{fig:web}b}). Each result includes the reported energy, reference band edge, crystal structure, calculation method, and source passage. Results from different publications can be viewed together. For example, a search for oxygen vacancies in CeO$_{2}$, V$_{O}$, returns seven levels from three papers that used HSE06, PBE+$U$, and a dielectric-dependent hybrid functional, including one level of an Er$_{Ce}$+V$_{O}$ complex.\cite{lany2024,huang2014ceo2,somjit2026ceo2} The reverse-lookup tab starts with a semiconductor and an energy, then lists defects with nearby reported defect levels (\textbf{Figure~\ref{fig:web}c}). For 0.47~eV above the VBM of GaN, with a tolerance of 0.03~eV, the results include several possible candidates: a carbon-on-gallium and nitrogen-vacancy complex, C$_{Ga}$+V$_{N}$, carbon replacing nitrogen, C$_{N}$, whose 0.47~eV hole trap its source assigns to the $+1/0$ donor level, and iron replacing gallium, Fe$_{Ga}$.\cite{qpod2022,src10106314983452,c106350066681,schultz2023gan} These results help identify possible explanations for an experimental signal from a photoluminescence, transient spectroscopy, cathodoluminescence, or other measurement, but additional evidence may be needed to confirm the defect assignment. Activation and photon energies include capture barriers or lattice relaxation, so the website labels the quantity type of each experimental record. \\

Three points should be considered when the records are reused. First, GGA functionals generally underestimate band gaps and can spread acceptor holes over several atoms. The reported levels should therefore be interpreted on the energy scale of the corresponding calculations. Second, classifying each defect by its deepest level makes defects with several transition levels more likely to be classified as deep. Third, some defect classes are dominated by particular data sources: QPOD supplies the monolayer calculations and many bulk impurity calculations, while the zinc-blende dataset supplies most interstitial defects. Some apparent differences between defect classes may therefore also reflect differences between sources. A level close to a band edge is only one requirement for useful doping; favorable formation energies and effective carrier activation are also needed. \\

\section{Data Availability}

The dataset is available as release data-v1.0 of the \texttt{DefectLevelDB} GitHub repository (\url{https://github.com/msehabibur/DefectLevelDB/releases/tag/data-v1.0}).\cite{dataset} It contains the two tables described in Data Records, \texttt{defectleveldb\_collected\_levels} and \texttt{defectleveldb\_model\_checks}, each as a .csv and a .jsonl.gz file, with all 32,731 collected levels, including the 613 levels outside the database. The levels in the database can also be browsed at \url{https://defectleveldb.defect-informatics.org/defectleveldb/}. \\

\section{Code Availability}

The prompts sent to the models, a notebook that repeats the collection with Opus~5.0 and the validation by GPT Sol~6.1, Opus~5.5, Muse Spark~1.3, and Fable~5.2 for one open-access paper, and a Python package, \texttt{defectleveldb}, with the comparison rules of the four-model check are available at \url{https://github.com/msehabibur/DefectLevelDB} under the Apache License 2.0. \\

\section*{Author Contributions}
M.H.R. and A.M.K. conceived the study. M.H.R. developed the database, performed the data collection and validation, analyzed the results, and prepared the manuscript. Y.Y. contributed to the data collection and verification. A.M.K. acquired the funding, supervised the research, provided guidance on the methodology and analysis, and edited the manuscript. All authors reviewed and approved the manuscript.

\section*{Funding}
This material is based upon work supported by the U.S. Department of Energy's Office of Energy Efficiency and Renewable Energy (EERE) under the Solar Energy Technology Office (SETO) Award Number DE-0009332. Funding for this work was also provided by the Alliance for Sustainable Energy, LLC, Managing and Operating Contractor for the National Laboratory of the Rockies for the U.S. DOE, and was supported in part by EERE under SETO Award Number 37989. A.M.K. additionally acknowledges funding from the 2025 U.S. Defense Advanced Research Projects Agency (DARPA) Young Faculty Award. This research used resources of the Argonne Leadership Computing Facility, including Crux, Polaris, and Aurora. The facility is a U.S. Department of Energy Office of Science User Facility operated under contract DE-AC02-06CH11357. This work also used the Anvil cluster at Purdue through allocations MAT260059 and MAT260074 from the Advanced Cyberinfrastructure Coordination Ecosystem: Services \& Support (ACCESS) program, supported by U.S. National Science Foundation grants 2138259, 2138286, 2138307, 2137603, and 2138296.

\end{document}